\documentclass[journal,twoside,web]{ieeecolor}
\usepackage{generic}
\usepackage{lcsys}
\usepackage{amsmath,amssymb,amsfonts}
\usepackage{mathtools}
\usepackage{cite}
\usepackage{algorithm}
\usepackage{graphicx}
\usepackage{booktabs}
\usepackage{eso-pic}
\AddToShipoutPictureBG*{\AtPageUpperLeft{\raisebox{-46pt}{\hspace*{48pt}\parbox{516pt}{\centering\scriptsize
This article has been accepted for publication in IEEE Control Systems Letters. DOI: 10.1109/LCSYS.2026.3757094.\\
\copyright~2026 IEEE. Personal use of this material is permitted. Permission from IEEE must be obtained for all other uses, in any current or future media, including reprinting/republishing this material for advertising or promotional purposes, creating new collective works, for resale or redistribution to servers or lists, or reuse of any copyrighted component of this work in other works.}}}}

\newenvironment{IEEEproof}[1][Proof]{\noindent\hspace{2em}{\itshape #1: }}{\widowpenalty=10000 \endproof}
\newtheorem{theorem}{Theorem}
\newtheorem{lemma}{Lemma}
\newtheorem{corollary}{Corollary}
\newtheorem{remark}{Remark}
\newtheorem{proposition}{Proposition}
\newtheorem{assumption}{Assumption}

\newcommand{\R}{\mathbb{R}}
\newcommand{\C}{\mathbb{C}}
\newcommand{\Z}{\mathbb{Z}}
\newcommand{\N}{\mathbb{N}}
\newcommand{\Real}{\operatorname{Re}}
\newcommand{\Imag}{\operatorname{Im}}
\newcommand{\sign}{\operatorname{sign}}
\newcommand{\atantwo}{\operatorname{atan2}}
\newcommand{\Res}{\operatorname{Res}}
\newcommand{\disc}{\operatorname{disc}}
\newcommand{\DR}{\Delta_R}
\newcommand{\DI}{\Delta_I}
\newcommand{\Dh}{\Delta_h}
\newcommand{\Dc}{\Delta_c}
\newcommand{\dxy}{\partial \Delta_{xy}}
\newcommand{\dwx}{\partial \Delta_{\omega x}}
\newcommand{\dwy}{\partial \Delta_{\omega y}}

\title{Generalized Crossing Direction Analysis for Retarded Delay Systems:
From the Imaginary Axis to Arbitrary Vertical Lines}

\author{
Suat Gumussoy, \IEEEmembership{Senior Member, IEEE}, Yacine Bouzidi, and Alban Quadrat
\thanks{Suat Gumussoy is with The University of Texas at Dallas, Richardson,
TX 75080 USA (e-mail: suat.gumussoy@utdallas.edu).}
\thanks{Yacine Bouzidi, independent researcher, resides in 75000 Paris, France
(e-mail: bouzidi.yacine@gmail.com).}
\thanks{Alban Quadrat is with Sorbonne Universit\'e, Universit\'e Paris Cit\'e,
CNRS, Inria Paris, IMJ-PRG, 75005 Paris, France (e-mail: alban.quadrat@inria.fr).}
}

\begin{document}

\maketitle
\thispagestyle{empty}

\begin{abstract}
The characterization of boundary-crossing roots of retarded time-delay
systems is well developed when the stability boundary is the imaginary
axis, where the unit magnitude of the delay term~$e^{-hs}$ yields algebraic
boundary-crossing equations. For a vertical line~$\Real(s) =
\sigma_0$, $\sigma_0 \neq 0$, this property fails and the boundary-crossing problem becomes
genuinely transcendental. For commensurate retarded systems and all but finitely many~$\sigma_0$, we
show that: (i)~the crossing direction is the sign of the derivative of a
phase--delay function along a real algebraic curve, which also certifies root
simplicity and transversality; (ii)~this sign is invariant along the finitely many
monotone arcs of this function, generalizing the imaginary-axis invariance;
(iii)~on each branch of this curve and for each phase index, the largest-frequency
point of the level set, when it is an admissible crossing, is destabilizing,
generalizing the Walton--Marshall result; (iv)~for
$\sigma_0>0$, all crossings lie in a bounded delay interval. This yields an
algorithm computing all crossings in a delay interval, validated independently
on an example.
\end{abstract}


\section{Introduction}\label{sec:intro}
\IEEEPARstart{T}{he} stability of a retarded time-delay system (RTDS)
\begin{equation}
\dot \xi(t) = \sum_{\nu=0}^{n_a} A_\nu\, \xi(t - \nu \, h), \quad \xi \in \R^n,\ A_\nu\in\R^{n\times n},\  h > 0,
\label{eq:rtds}
\end{equation}
with respect to the delay~$h$ is governed by the characteristic equation of \eqref{eq:rtds} defined by
\begin{eqnarray}
\Delta(s,e^{-hs}) & = &  \det\left(s \, I_n-\sum_{\nu=0}^{n_a} A_\nu \, e^{-\nu h s} \right) \nonumber \\
& = & \sum_{k=0}^{N} a_k(s)\, e^{-khs} = 0,
\label{eq:cheq}
\end{eqnarray}
where~$a_k \in \R[s]$ are the coefficients of the expansion of the determinant in powers of~$e^{-hs}$, $a_N \not\equiv 0$, $N \leq n\,n_a$, and
$a_0(s) = \det(sI_n - A_0)$ has strictly largest degree,
$\deg a_0 = n > \deg a_k$ for $k \geq 1$ (every term of the determinant
contributing to $a_k$, $k \geq 1$, contains at least one delay factor
in place of a factor of~$s$). Throughout, we write
\begin{equation}\label{eq:Delta(s,z)}
\Delta(s,z) := \sum_{k=0}^{N} a_k(s)\, z^k \in \R[s,z]
\end{equation}
for the bivariate polynomial obtained by treating $z = e^{-hs}$ as an
independent variable, so that~\eqref{eq:cheq} reads $\Delta(s, e^{-hs}) = 0$.
This equation is transcendental with infinite-dimensional spectrum, and the
asymptotic stability analysis with respect to~$h$ requires the computation of
the critical delays at which roots of~$\Delta$ cross a stability boundary.
Commensurate (rationally dependent) delays, e.g., cascaded identical delay
elements, are the standard setting of exact
methods~\cite{waltonmarshall1987,olgac2002,bouzidi19}; we use this structure only
through the polynomial dependence of~$\Delta$ on $z=e^{-hs}$, which makes the set $V$, defined by~\eqref{def:V} below, a curve.

When the boundary is the imaginary axis,
$\Real(s) = 0$, the term $e^{-hs}$ has unit magnitude, which yields a purely
algebraic characterization of boundary-crossing roots. This property
underlies all major exact methods: delay elimination, the Schur--Cohn
procedure, Rekasius substitution, the cluster treatment of characteristic
roots~\cite{olgac2002}, Kronecker sum/multiplication
techniques, and the Rational Univariate Representation approach~\cite{niculescu2001,gu2003,michielsniculescu2014,pekar2018,bouzidi19}.

A natural extension is to ask the same question with respect to any
vertical line~$\Real(s) = \sigma_0$, motivated by settling-time
specifications, stability margins for
robustness~\cite{filipovic2002}, and root-locus
techniques~\cite{gumussoymichiels2012}. This problem is referred to as
\emph{relative stability analysis}. For $\sigma_0<0$, no roots in $\Real(s)\geq\sigma_0$ certifies the decay
rate~$|\sigma_0|$; for $\sigma_0>0$, it only bounds the spectral abscissa.
The imaginary-axis property---the unit
magnitude of~$e^{-hs}$---no longer holds, and the magnitude and phase of
the delay term become coupled, producing a nonlinear equation. The shift $s=\sigma_0+\lambda$ does not help directly, since the coefficients
$a_k(\sigma_0+\lambda)e^{-kh\sigma_0}$ then depend on~$h$. Sufficient
conditions for $\sigma$-stability (exponential stability with a prescribed
decay rate) are available through Lyapunov--Krasovskii functionals and
LMIs~\cite{mondie2005}, boundary criteria exclude roots from a half-plane
for a fixed delay~\cite{huhu1996,sun2006}, and the rightmost roots can be located numerically~\cite{breda2005},
but none of these yields an exact characterization of the delays at which roots
cross~$\Real(s) = \sigma_0$, nor of the crossing directions. For a
single exponential term ($N=1$), delay-dependent coefficients are covered by the
geometric criteria of Beretta and Kuang~\cite{beretta2002}, extended to two delays
in~\cite{an2019}, and the closed loop of SISO dead-time systems was treated
in~\cite{gumussoy2012}. To our best knowledge, an exact characterization of crossing
delays and directions on $\Real(s)=\sigma_0\neq0$ is not available for general
commensurate systems with arbitrary~$N$.

\textbf{Contributions.} We provide an exact characterization of the boundary crossings and their directions on a generic vertical line for
RTDS of the form~\eqref{eq:rtds}. Specifically:
\begin{enumerate}
\item We characterize the boundary-crossing roots as the common real zeros
of two polynomial equations and one transcendental equation with $h>0$
(Section~\ref{sec:characterization}), for all $\sigma_0$ outside a finite set
(Lemma~\ref{lem:generic}).
\item We derive a closed-form expression for the crossing direction
(Theorem~\ref{thm:cd}), generalizing the imaginary-axis crossing-direction
formula~\cite[\S2]{mirkin2020}, which also certifies root simplicity.
\item We show that the number of changes of crossing direction is finite
(Lemma~\ref{lem:finite}), generalizing the invariance property of the
imaginary-axis case to any vertical line (Corollary~\ref{cor:invariance}),
 that, on every branch and for every phase index, the largest-frequency point of
the level set is destabilizing whenever it is an admissible crossing
(Lemma~\ref{lem:last}), generalizing the
Walton--Marshall direct method~\cite[\S6.2]{waltonmarshall1987} to any
vertical line, and bound the crossing delays for $\sigma_0>0$
(Proposition~\ref{prop:pos}).
\item As a direct consequence, we obtain a complete algorithm for all crossings in a
delay interval (Algorithm~\ref{alg:cross}).
\end{enumerate}

\section{Boundary-Crossing Characterization}
\label{sec:characterization}

Throughout we fix $\sigma_0 \in \R$ and consider the boundary
$\Real(s) = \sigma_0$. On this boundary, the delay term~$e^{-hs}$ satisfies
\begin{equation}
e^{-h(\sigma_0 + j\omega)} = x - jy, \quad
\begin{cases} x = e^{-h\sigma_0}\cos(h \, \omega), \\ y = e^{-h\sigma_0}\sin(h \, \omega). \end{cases}
\label{eq:zsub}
\end{equation}
Substituting~$s = \sigma_0 + j\omega$ and~$e^{-hs} = x - jy$
into~\eqref{eq:cheq} yields
\begin{equation}
\sum_{k=0}^N a_k(\sigma_0 + j\omega)(x - jy)^k = \DR(\omega,x,y) + j\,\DI(\omega,x,y),
\label{eq:DRI}
\end{equation}
where $\DR, \DI \in \R[\omega, x, y]$ are real polynomials.

The magnitude equation in~\eqref{eq:zsub} gives
$\left |e^{-h s} \right |=e^{-h\sigma_0}=\sqrt{x^2+y^2}$.
Provided $\sigma_0 \neq 0$, i.e., $s$ is not on the imaginary axis, solving the above identity for the delay yields
\begin{equation}
h = \frac{\eta(x,y)}{\sigma_0},
\quad  \eta(x,y) := -\ln \left (\sqrt{x^2+y^2} \right).
\label{eq:hexpr}
\end{equation}
By~\eqref{eq:zsub},
$x=\sqrt{x^2+y^2} \, \cos(h \, \omega)$, $y=\sqrt{x^2+y^2} \, \sin(h \, \omega)$,
so that $h\,\omega$ is the polar angle of the point $(x,y)\neq(0,0)$, determined
modulo~$2\pi$:
\begin{equation}\label{eq:h/x-y}
\exists \;  l \in \Z: \quad  h \, \omega=\atantwo(y,x) - 2\pi \,  l,
\end{equation}
where $\atantwo$ denotes the two-argument arctangent function ranging in
$(-\pi, \pi]$, i.e., $\atantwo(y,x)=\arg(x+jy)=-\arg z$ (the relation $\tan(h\,\omega) = y/x$ alone would fix $h\,\omega$
only modulo~$\pi$). Let us now set
\begin{equation}\label{eq:Dhdef}
\Dh(\omega,x,y) := \sigma_0\,\atantwo(y,x) + \omega\, \ln \left (\sqrt{x^2+y^2} \right).
\end{equation}
Substituting~\eqref{eq:hexpr} into (\ref{eq:h/x-y}) and multiplying by~$\sigma_0$, we get
\begin{equation}
\exists \;  l \in \Z: \quad  \Dh(\omega,x,y) = 2\pi \, \sigma_0\,l.
\label{eq:Dh}
\end{equation}
The boundary-crossing roots of~\eqref{eq:cheq} with $\sigma_0\neq0$ are therefore in one-to-one
correspondence with the real zeros of the system
\begin{align}
\DR(\omega,x,y) &= 0, \label{eq:sys1}\\
\DI(\omega,x,y) &= 0, \label{eq:sys2}\\
\exists \;  l \in \Z: \; \Dh(\omega,x,y) &= 2\pi \, \sigma_0\,l,
 \label{eq:sys3}
\end{align}
that satisfy the admissibility condition $h=\eta(x,y)/\sigma_0>0$, which is equivalent to

\begin{equation}\label{eq:adm}
x^2+y^2>1 \ \text{ if } \sigma_0<0, \quad 0<x^2+y^2<1 \ \text{ if } \sigma_0>0 .
\end{equation}

We call the integer~$l$ in \eqref{eq:h/x-y} and~\eqref{eq:sys3} the \emph{phase index}
of the crossing: $-l$ counts the full turns of the phase $h\omega$.

Since $\DR$ and $\DI$ are real polynomials, 
\begin{equation}\label{def:V}
V := \{(\omega,x,y) \in \R^3  \; | \;  \DR = \DI = 0\}
\end{equation}
is a real affine algebraic set.
For fixed~$l \in \Z$, the simultaneous zeros of~\eqref{eq:sys1}--\eqref{eq:sys3}
are points where this algebraic set intersects the transcendental hypersurface defined by \eqref{eq:sys3}.
We denote by $V^+\subset V$ the \emph{admissible subset} defined by~\eqref{eq:adm}. Points of
$V\setminus V^+$ correspond to $h\leq0$ and have no physical meaning, but the
analysis below is carried out on the whole of~$V$.

\begin{remark}\label{rem:sigma_0=0}
For $\sigma_0=0$ (the imaginary axis), \eqref{eq:sys3} reads $\omega\ln\big(\sqrt{x^2+y^2}\big)=0$, i.e., $x^2+y^2=1$ (for $\omega=0$, $s=0$ and $x=1$, $y=0$). Thus this case is a limit case of \eqref{eq:sys3}, described by the \emph{polynomial} constraint $x^2+y^2=1$, which together with \eqref{eq:h/x-y} determines $h$. As explained in \cite{bouzidi19}, the zero-dimensional polynomial system defined by \eqref{eq:sys1}, \eqref{eq:sys2}, and $x^2+y^2=1$ is efficiently and reliably solved by a M\"obius transformation and the Rational Univariate Representation. 
\end{remark}

We adopt a
structural assumption on the system and genericity assumptions on~$\sigma_0$.

\begin{assumption}[Structure]\label{ass:struct}
The resultant $\Res_z(\Delta,\partial_z\Delta)\in\R[s]$ of $\Delta$ and $\partial_z\Delta$
with respect to~$z$~\cite{cox2013} is not identically zero, i.e., $\Delta$ has no
repeated factor of positive degree in~$z$.
\end{assumption}

\begin{assumption}[Genericity]
\label{ass:gen}
With the notation \eqref{eq:Delta(s,z)}, the parameter~$\sigma_0$ is chosen such that:
\begin{enumerate}
\item[(G1)]
For all~$\omega \in \R$, the polynomial $\Delta(\sigma_0 + j\omega, z) \in \C[z]$ has exactly~$N$ simple roots in~$z$.
\item[(G2)] For all $\omega \in \R$, $a_0(\sigma_0 + j\omega) \neq 0$, i.e., the delay free part $\dot{\xi}(t)=A_0 \, \xi(t)$ of \eqref{eq:rtds} has no poles on the vertical line $\Real(s) =\sigma_0$.
\end{enumerate}
\end{assumption}

\begin{lemma}\label{lem:generic}
Let $D:=\disc_z\Delta\in\R[s]$ be the discriminant of $\Delta$ with respect to~$z$, which,
where $a_N(s)\neq0$, vanishes iff $\Delta(s,\cdot)$ has a repeated root~\cite{cox2013}.
Under Assumption~\ref{ass:struct}, (G1)--(G2) hold for every $\sigma_0$ outside the finite set
\[E:=\{\Real(s) \,|\, s\in\C,\ a_0(s)\,a_N(s)\,D(s)=0\}.\]
\end{lemma}
\begin{IEEEproof}
Since $\Res_z(\Delta,\partial_z\Delta)=\pm a_N D$~\cite{cox2013}, $a_N D\not\equiv0$, and
$a_0\not\equiv0$; hence $a_0a_ND$ is a nonzero polynomial with finitely many complex roots, and $E$
is finite. For $\sigma_0\notin E$ and $s=\sigma_0+j\omega$,
$a_N(s)\neq0$ gives $\deg_z\Delta(s,\cdot)=N$, $D(s)\neq0$ makes its roots simple,
and $a_0(s)\neq0$ is~(G2).
\end{IEEEproof}

Assumption~\ref{ass:struct} cannot be dropped: for $A_0=A_1=-I_2$,
$\Delta=(s+1+z)^2$ and (G1) fails for every $\sigma_0$. If Assumption~\ref{ass:struct} is not satisfied, one analyzes the
square-free part of~$\Delta$, which has the same characteristic roots (up to
multiplicity) and is again retarded, i.e., satisfies $\deg a_0>\deg a_k$: writing
$f=c_f(z)s^{d_f}+{}$(lower powers of~$s$), we have $c_{fg}=c_fc_g$, and $c_\Delta=1$ since
$s^n$ appears only in~$a_0$; hence $c_f$ is constant for each factor~$f$ of the square-free part of~$\Delta$.

A consequence of~(G1) is that the Jacobian-style minor
$\dxy := \partial_x\DR\,\partial_y\DI - \partial_x\DI\,\partial_y\DR$
does not vanish on~$V$. Indeed, by the Cauchy--Riemann equations for the
holomorphic dependence of~$\Delta$ on~$z = x - jy$, i.e., $\partial_y\DI = -\partial_x\DR$ and $\partial_y\DR = \partial_x\DI$,
we have $2\,\partial_z\Delta=(\partial_x+j\,\partial_y)(\DR+j\,\DI)=2\,(\partial_x\DR+j\,\partial_x\DI)=2\,\partial_x\Delta$ and 
\[\dxy = -\big[(\partial_x\DR)^2 + (\partial_x\DI)^2\big]=-|\partial_x\Delta|^2=-|\partial_z\Delta|^2\neq0\] by~(G1).

\section{Crossing Direction Analysis}
\label{sec:crossing}

 The crossing direction at
a boundary-crossing root~$s_c = \sigma_0 + j\omega_c$ with corresponding
delay~$h_c$ is defined as

\begin{equation}
\mathrm{CD}(s_c, h_c) := \sign\!\left(\Real\!\left(\left.\frac{\partial s}{\partial h}\right|_{s = s_c,\,h = h_c}\right)\right),
\label{eq:CDdef}
\end{equation}
provided $s_c$ is a simple root. $\mathrm{CD}=+1$ means motion to the right of the
chosen line, which for $\sigma_0\neq0$ is not the same as loss of asymptotic stability; we nevertheless call such a crossing \emph{destabilizing} (with respect to the line).

\subsection{Crossing direction formula}

\begin{theorem}\label{thm:cd}
Under Assumption~\ref{ass:gen}, let $s_c = \sigma_0 + j\omega_c$ be a root of
$F(s,h):=\Delta(s,e^{-hs})$ for \mbox{$h=h_c>0$}, 
$z_c:=e^{-h_cs_c}=x_c-jy_c$, and set
\[B_c := \partial_sF(s_c,h_c)/\big(z_c\,\partial_z\Delta(s_c,z_c)\big).\] Then, with $\Dc$ defined in~\eqref{eq:Dcdef}, we have:

\begin{enumerate}
\item[(i)] $s_c$ is a simple root if and only if $B_c\neq0$, and then
\begin{equation}
\Real\Big(\frac{\partial s}{\partial h}\Big|_{(s_c,h_c)}\Big)=\frac{\Dc(\omega_c,x_c,y_c)}{|B_c|^2};
\label{eq:ReB}
\end{equation}
\item[(ii)] if $\Dc(\omega_c,x_c,y_c)\neq0$, then $s_c$ is simple, the crossing is
transversal, and
\end{enumerate}

\begin{equation}
\mathrm{CD}(s_c,h_c) = \sign\!\left(\Dc(\omega_c, x_c, y_c)\right),
\label{eq:cd}
\end{equation}
where
\begin{equation}
\Dc := \frac{\partial \Dh}{\partial \omega} - \frac{\partial \Dh}{\partial x}\,\frac{\dwy}{\dxy} + \frac{\partial \Dh}{\partial y}\,\frac{\dwx}{\dxy},
\label{eq:Dcdef}
\end{equation}
and $\partial \Delta_{\bullet \star} := (\partial \DR/\partial \bullet)(\partial \DI/\partial \star) - (\partial \DI/\partial \bullet)(\partial \DR/\partial \star)$.
Conversely, multiple roots ($B_c=0$) and tangential contacts of simple roots ($B_c\neq0$) on $\Real(s)=\sigma_0$ satisfy $\Dc=0$.
\end{theorem}

\begin{IEEEproof}
\emph{Step~1 (local graph).} By (G1), $\partial_z\Delta(s_c,z_c)\neq0$, so near $(s_c,z_c)$
the solutions of $\Delta(s,z)=0$ form the graph of a holomorphic function $z=\zeta(s)$ with
$\zeta':=d\zeta/ds=-\partial_s\Delta/\partial_z\Delta$. By (G2), $z_c\neq0$, since $\Delta(s,0)=a_0(s)$.

\emph{Step~2 (simplicity and $\partial s/\partial h$).} Since $\partial_se^{-hs}=-hz$ and
$\partial_he^{-hs}=-sz$, the chain rule applied to~$F$ and Step~1 give, at $(s_c,h_c)$, $\partial_hF=-s_cz_c\,\partial_z\Delta$ and
$\partial_sF=\partial_s\Delta-h_cz_c\,\partial_z\Delta=-z_c\,\partial_z\Delta\,(\zeta'(s_c)/z_c+h_c)$. Hence $B_c=-(\zeta'(s_c)/z_c+h_c)$, and $\partial_sF=0$ iff $B_c=0$: $s_c$ is simple iff $B_c\neq0$.
If $B_c\neq0$, the implicit function theorem applied to~$F=0$ gives $\partial s/\partial h=-\partial_hF/\partial_sF=s_c/B_c$,
so $\Real(\partial s/\partial h)=\Real(s_c\bar B_c)/|B_c|^2$. It remains to show
$\Real(s_c\bar B_c)=\Dc$.

\emph{Step~3 (the numerator is a derivative along~$V$).} On the line,
$z(\omega):=\zeta(\sigma_0+j\omega)=x(\omega)-jy(\omega)$ is the branch of~$V$ through
$(\omega_c,x_c,y_c)$, and $\dot z:=\tfrac{dz}{d\omega}=\tfrac{dz}{ds}\,\tfrac{ds}{d\omega}=j\zeta'$. With $\rho:=\ln|z|$ and $\vartheta:=\atantwo(y,x)$
(continuously lifted, see Remark~\ref{rem:lift}), $\ln z=\rho-j\vartheta$, so
$\zeta'/z=\tfrac{d\ln z}{ds}=\tfrac{d\ln z}{d\omega}\,\tfrac{d\omega}{ds}=-j\tfrac{d\ln z}{d\omega}=-\dot\vartheta-j\dot\rho$ and
$B_c=(\dot\vartheta-h_c+j\dot\rho)\big|_{\omega=\omega_c}$. Since $\sigma_0h_c=-\rho(\omega_c)$ by~\eqref{eq:hexpr},
\[
\begin{aligned}
\Real(s_c\bar B_c)&=\big(\sigma_0(\dot\vartheta-h_c)+\omega\dot\rho\big)\big|_{\omega=\omega_c}\\
&=\tfrac{d}{d\omega}\big(\sigma_0\vartheta+\omega\rho\big)\big|_{\omega=\omega_c}=\tfrac{d\Dh}{d\omega}\big|_{\omega=\omega_c},
\end{aligned}
\]
the total derivative of the phase--delay function~\eqref{eq:Dhdef} along~$V$.

\emph{Step~4 (explicit formula for $d\Dh/d\omega$).} Using $\dxy \neq 0$ (Assumption~\ref{ass:gen}; see the last paragraph of Section~\ref{sec:characterization}), the implicit function theorem
applied to $\DR = \DI = 0$  shows that $(x, \, y)$ can be considered as a curve in $\omega$%
, and Cramer's rule applied to $\frac{d\DR}{d\omega}=\frac{d\DI}{d\omega}=0$ gives
$\frac{\partial x}{\partial \omega} = -\frac{\dwy}{\dxy}$, 
$\frac{\partial y}{\partial \omega} =\frac{\dwx}{\dxy}$.
Finally, substitution into the chain rule gives~\eqref{eq:Dcdef}, which proves~(i).
\emph{Step~5 (part (ii)).} If $\Dc\neq0$, then $\Real(s_c\bar B_c)\neq0$, so $B_c\neq0$
and, by~(i), $s_c$ is simple and $\Real(\partial s/\partial h)=\Dc/|B_c|^2$ is nonzero with
the sign of~$\Dc$, completing the proof.
\end{IEEEproof}

\begin{remark}[Scope of Theorem~\ref{thm:cd}]\label{rem:ift}
The classical formula $\partial s/\partial h=-\partial_hF/\partial_sF$ holds on any line;
\eqref{eq:ReB} is its expression on~$V$. What is new is that $\Dc$ depends only on
the point of~$V$ (not on $h$ or~$l$) and is the derivative of the phase--delay
function along~$V$ (Proposition~\ref{prop:branchid}); for $N=1$, a related criterion
uses the derivative of a phase function of the delay~\cite[Th.~2.2]{beretta2002}.
Multiple roots on
$\Real(s)=\sigma_0$, the target of multiplicity-induced-dominancy
designs~\cite{mazanti2021}, satisfy $B_c=\Dc=0$; e.g., $F=s+e^{-hs}$ at
$(s,h)=(-e,1/e)$ for $\sigma_0=-e$.
\end{remark}

\subsection{The algebraic set~$V$ and the key identity}

\begin{proposition}\label{prop:branchid}
Under Assumption~\ref{ass:gen},
$V$ defined by~\eqref{def:V} is a real-analytic 1-manifold of $\R^3$,
which decomposes into~$N$ distinct branches
\[
V_k = \{(\omega, x_k(\omega), y_k(\omega)) \; | \;  \omega \in \R\}, \quad k = 1,\ldots,N,
\]
each of them is a global graph of real-analytic functions $x_k, y_k : \R \longrightarrow \R$.
If we define
\begin{equation}
\Theta_k(\omega) := \Dh(\omega, x_k(\omega), y_k(\omega)), \quad k = 1, \ldots, N,
\label{eq:Thetak}
\end{equation}
as the continuous lift of~$\Dh$ along~$V_k$ \textup{(see Remark~\ref{rem:lift})}, then
\begin{equation}
\dot{\Theta}_k(\omega):=\dfrac{d\Theta_k(\omega)}{d\omega}=\Dc(\omega, x_k(\omega), y_k(\omega)) .
\label{eq:keyid}
\end{equation}
\end{proposition}

\begin{IEEEproof}
By Assumption~\ref{ass:gen}, for each $\omega \in \R$, the polynomial $\Delta(\sigma_0 + j\omega, z) \in
\C[z]$ has degree~$N$ with~$N$ simple roots.
The implicit function theorem applied to $F(\omega, x, y) := (\DR, \DI)$
gives, with $\det \partial_{(x,y)} F = \dxy \neq 0$, that~$(x, y)$ are
real-analytic functions of~$\omega$ locally. Since~$\R$ is simply connected,
the~$N$-fold covering $\pi : V \longrightarrow \R$, $(\omega, x, y) \longmapsto \omega$, is
trivial, yielding~$N$ globally defined real-analytic branches. 
Identity~\eqref{eq:keyid} is the chain-rule and Cramer's-rule computation at the end of the proof of Theorem~\ref{thm:cd}, carried out along~$V_k$.
\end{IEEEproof}

\begin{remark}[Continuous lift of~$\Dh$]\label{rem:lift}
The function~$\atantwo$ is discontinuous on the negative real axis. Along
each branch~$V_k$, we replace $\atantwo(y_k(\omega), x_k(\omega))$ by its
real-analytic continuous lift $\widetilde{\arg}_k(\omega)$, defined by
analytic continuation. The derivative~${\dot{\Theta}_k}$ is intrinsic, since the
ambiguity in the lift differs only by integer multiples of~$2\pi\sigma_0$,
which vanish under differentiation.
Explicitly, for $(x,y)\neq(0,0)$,  
$\partial_x\atantwo(y,x)=-y/(x^2+y^2)$ and
$\partial_y\atantwo(y,x)=x/(x^2+y^2)$, also across the negative real axis for the
lift; hence, in~\eqref{eq:Dcdef}, 
\[\begin{gathered}
\partial_\omega\Dh =\ln\big(\sqrt{x^2+y^2}\big), \quad 
\partial_x\Dh =(\omega \, x-\sigma_0 \, y)/(x^2+y^2), \\
\partial_y\Dh  =(\omega \, y+\sigma_0 \, x)/(x^2+y^2).
\end{gathered}\]
\end{remark}

\begin{remark}[The imaginary axis]\label{rem:imag}
Theorem~\ref{thm:cd} and its proof do not use $\sigma_0\neq0$. For $\sigma_0=0$,
$\Dh=\omega\ln\big(\sqrt{x^2+y^2}\big)$ and, at a crossing ($|z|=1$),
$\Dc=\omega_c\big(\tfrac{d}{d\omega}\ln|z_k(\omega)|\big)\big|_{\omega=\omega_c}$: for $\omega_c>0$, a crossing is destabilizing iff
$z_k(\omega)$ leaves the unit disc as $\omega$ increases. These $z_k(\omega)$ are the
generalized eigenvalues of frequency-sweeping tests~\cite[Th.~2.2, 2.6]{gu2003},
\cite{chen1995}. For $\sigma_0=0$, Theorem~\ref{thm:cd} thus recovers, at simple roots,
the reading of the crossing direction from the frequency-sweeping curves
$|z_k(\omega)|$ of~\cite{li2015}, which also covers multiple roots. Moreover, one point of~$V$ then carries all delays
$h_l=(\atantwo(y_c,x_c)-2\pi l)/\omega_c$, $l\in\Z$, which thus share one direction:
the classical invariance property~\cite{olgac2002,michielsniculescu2014}.
\end{remark}

\subsection{Finiteness}

\begin{lemma}\label{lem:finite}
Under Assumption~\ref{ass:gen}, the set
\[
Z := \{(\omega, x, y) \in \R^3 \; | \;  \DR = \DI = \Dc = 0\}
\]
is finite.
\end{lemma}

\begin{IEEEproof}
By Proposition~\ref{prop:branchid}, $Z_k:=Z\cap V_k$ corresponds to the zeros of
$\dot\Theta_k$. Since $x_k,y_k$ are real-analytic, $(x_k,y_k)\neq(0,0)$ by (G2), and the
lift of $\atantwo$ is real-analytic (see Remark~\ref{rem:lift}), $\dot\Theta_k$ is
real-analytic on~$\R$; by Corollary~\ref{cor:asymptotic} in the Appendix, it is positive
for $|\omega|>\omega_\Theta^*$. Its zeros are thus isolated and contained in
$[-\omega_\Theta^*,\omega_\Theta^*]$, hence finitely many, for each of the $N$ branches.
\end{IEEEproof}

\subsection{Invariance of the crossing direction}

By conjugate symmetry, crossings come in pairs $\sigma_0\pm j\omega_c$ and it
suffices to consider $\omega\geq0$.

\begin{corollary}\label{cor:invariance}
Let $\omega_1<\cdots<\omega_m$ be the \emph{distinct} $\omega$-coordinates of the
points of~$Z$ with $\omega\geq0$ ($m=0$ if none), $\omega_0:=0$, $\omega_{m+1}:=\infty$, and
$I_i:=(\omega_i,\omega_{i+1})$ ($I_0:=[0,\omega_1)$ if $\omega_1>0$). For every branch~$V_k$
and~$i$: (i)~$\Theta_k$ is strictly monotone on~$I_i$, so all crossings on~$V_k$ with
$\omega_c\in I_i$ have the same direction, whatever their $h_c$ and~$l$, and each level
$2\pi\sigma_0l$ is attained at most once there; (ii)~along~$V_k$, the direction changes at
most $m_k\leq m$ times, $m_k$ being the number of zeros of odd multiplicity of
$\dot\Theta_k$ on $(0,\infty)$; if $m_k=0$, all crossings on~$V_k$ are destabilizing.

\end{corollary}

\begin{IEEEproof}
By Theorem~\ref{thm:cd}, the crossing direction equals $\sign(\Dc)$. By
Proposition~\ref{prop:branchid}, $\Dc$ restricted to a branch~$V_k$ equals
${\dot{\Theta}_k}(\omega)$, whose zeros on $(0,\infty)$ are among the~$\omega_i$. As
$\dot\Theta_k$ is positive for large~$\omega$ (see Corollary~\ref{cor:asymptotic}), (i)--(ii)
follow. 
\end{IEEEproof}

Directions may differ between branches at the same~$\omega$. For $\sigma_0\neq0$, a
point of $V^+$ carries one delay $h=\eta/\sigma_0$; the crossings with successive phase
indices on a monotone arc of~$\Theta_k$ replace the periodic delay sequence of
Remark~\ref{rem:imag}.

\subsection{The last crossings are destabilizing}

\begin{lemma}\label{lem:last}
Under Assumption~\ref{ass:gen}, for every branch $V_k$:
\begin{itemize}
\item[(a)] $\dot\Theta_k>0$ on $(\omega_m,+\infty)$, so every admissible crossing with
$\omega_c>\omega_m$ moves to the right of $\Real(s)=\sigma_0$ as $h$ increases;
\item[(b)] for every phase index $l\in\Z$ such that the set \[L_{k,l}:=\{\omega>0 \,|\,\Theta_k(\omega)=2\pi\sigma_0l\}\]
is nonempty, $\omega_{k,l}:=\max L_{k,l}$ exists, and if $\Dc\neq0$ at the corresponding
point, $\dot\Theta_k(\omega_{k,l})>0$, i.e., this crossing (if admissible) is destabilizing.
\end{itemize}

\end{lemma}

\begin{IEEEproof}
(a) $\dot\Theta_k$ is continuous, has no zero on $(\omega_m,\infty)$, and is
positive for large~$\omega$ (see Corollary~\ref{cor:asymptotic}). (b) Since we have
$\Theta_k(\omega)\longrightarrow+\infty$ (see Corollary~\ref{cor:asymptotic}), $L_{k,l}$ is bounded and
closed in $(0,\infty)$, and $\Theta_k-2\pi\sigma_0l>0$ on $(\omega_{k,l},\infty)$; hence
$\dot\Theta_k(\omega_{k,l})\geq0$, and $\neq0$ by assumption. Conclude with
Theorem~\ref{thm:cd} and Proposition~\ref{prop:branchid}.
\end{IEEEproof}

\begin{remark}
Lemma~\ref{lem:last} generalizes the Walton--Marshall result
\cite[\S6.2]{waltonmarshall1987}, which states that the last crossing
frequency on the imaginary axis is always destabilizing; for $\sigma_0=0$, all phase indices give the single condition $\Dh=0$, i.e.,
$|z|=1$, and (b) is this result on each branch. 
Both parts concern the curve~$V$ for every~$\sigma_0$, and physical crossings only
at admissible points: for $\sigma_0>0$, (a) may be vacuous ($V^+$ is bounded; see
Proposition~\ref{prop:pos} below), and (b) gives no information on a level whose
largest-frequency point $\omega_{k,l}$ is not admissible ($h\leq0$).
\end{remark}

\subsection{Lines to the right of the imaginary axis}
For $R>0$, let $\bar\omega(R)$ be the largest real zero ($0$ if none) of
\[p_R(\omega):=|a_0(\sigma_0+j\omega)|^2-N \, \sum_{k=1}^N|a_k(\sigma_0+j\omega)|^2 \, R^{2k}\in\R[\omega],\]
which is even and has a positive leading coefficient. Now, if $|z|\leq R$ and
$\Delta(\sigma_0+j\omega,z)=0$, then
\[|a_0|\leq\sum_{k=1}^N|a_k| \, R^k\leq\Big(N\sum_{k=1}^N|a_k|^2 \, R^{2k}\Big)^{1/2},\]
i.e., $p_R(\omega)\leq0$. Hence, we have
\begin{equation}\label{eq:wbar}
|\omega|>\bar\omega(R)\ \Longrightarrow\ |z_k(\omega)|>R,\quad k=1,\ldots,N.
\end{equation}

\begin{proposition}\label{prop:pos}
Let $\sigma_0>0$ satisfy Assumption~\ref{ass:gen}. Then: (i) $\mathrm{proj}_\omega(V^+)\subset\{|\omega|\leq\bar\omega(1)\}$;
(ii) all crossings occur for \mbox{$h\in(0,\bar h]$}, where
\[\bar h:=-\sigma_0^{-1}\ln\min\big\{|z_k(\omega)| \;\big|\; |\omega|\leq\bar\omega(1),\,k\big\}<\infty,\]
and they are finitely many; (iii) for $h>\bar h$, the number of roots of~\eqref{eq:cheq}
in $\Real(s)>\sigma_0$ equals that of~$a_0$.
\end{proposition}
\begin{IEEEproof}
(i) follows from \eqref{eq:adm} and \eqref{eq:wbar}. (ii) The minimum is positive by (G2)
and compactness, $h=-\ln|z|/\sigma_0$, and each analytic nonconstant $\Theta_k$ attains
finitely many levels, finitely often, on a compact set. (iii) For $\Real(s)\geq\sigma_0$,
$|e^{-hs}|<1$, so there are no roots with $|s|\geq\rho_0$ ($\rho_0$ independent of~$h$);
the root count in $\Real(s)>\sigma_0$ is thus constant for $h>\bar h$, and Rouch\'e's
theorem as $h\longrightarrow\infty$ gives that of~$a_0$.
\end{IEEEproof}

\section{Computing All Crossings}\label{sec:alg}

\begin{algorithm}[t]
\caption{Crossings on $\Real(s)=\sigma_0\neq0$ for $h\in(0,H]$}\label{alg:cross}
\footnotesize
\begin{enumerate}
\item Set $R:=\max(1,e^{-\sigma_0H})$ and compute $\bar\omega(R)$ from $p_R$.
\item On $[0,\bar\omega(R)]$, compute the branches $z_k(\omega)$ (i.e., the roots of
the polynomial $\Delta(\sigma_0+j\omega,\cdot)$), the lifts $\Theta_k$ (started at the principal value at
$\omega=0$ and continued along the branch), the zeros $Z_k$ of $\dot\Theta_k=\Dc$, evaluated
by~\eqref{eq:Dcdef}, and the monotone pieces of~$\Theta_k$.
\item For each $k$ and each monotone piece $[\alpha,\beta]$ of~$\Theta_k$, for each $l\in\Z$ with $2\pi\sigma_0l$ between
$\Theta_k(\alpha)$ and $\Theta_k(\beta)$, find the unique $\omega_c$ with
$\Theta_k(\omega_c)=2\pi\sigma_0l$ by bisection; set $h_c:=-\ln|z_k(\omega_c)|/\sigma_0$ and keep it
if $0<h_c\leq H$, with $\mathrm{CD}=\sign\dot\Theta_k$ on the piece.
\item Sort by $h_c$; set $N_U(0^+):=$ number of roots of the polynomial $\Delta(s,1)$ in
$\Real(s)>\sigma_0$; at each crossing add $2\,\mathrm{CD}$ ($\mathrm{CD}$ if $\omega_c=0$).
\end{enumerate}
\end{algorithm}

\begin{proposition}\label{prop:complete}
Let $\sigma_0\neq0$ satisfy Assumption~\ref{ass:gen} and consider $H>0$. If the sets $Z_k$ are
certified, no level $2\pi\sigma_0l$ is attained at a point of $Z_k$ with $0<h\leq H$, and
$\Delta(s,1)$ (the case $h=0$, i.e., $\dot\xi=(\sum_\nu A_\nu)\xi$) has no root on $\Real(s)=\sigma_0$, Algorithm~\ref{alg:cross} returns all boundary crossings with
$h\in(0,H]$ and $\omega_c\geq0$, their directions, and the number $N_U(h)$ of characteristic roots
in $\Real(s)>\sigma_0$ for all $h\in(0,H]$ that are not crossing delays.
\end{proposition}
\begin{IEEEproof}
By~\eqref{eq:hexpr}, $|z|=e^{-\sigma_0h}$; hence $0<h\leq H$ implies $|z|\leq e^{-\sigma_0H}$ if
$\sigma_0<0$ and $|z|<1$ if $\sigma_0>0$, i.e., $|z|\leq R$ in both cases, so we have $\omega_c\leq\bar\omega(R)$
by~\eqref{eq:wbar}. On each piece, $\Theta_k$ is strictly monotone, so each level in
its range is attained exactly once, at a point where $\Dc\neq0$; directions follow from
Theorem~\ref{thm:cd}. For retarded systems, the roots in $\Real(s)>\sigma_0$ tend to
those of $\Delta(s,1)$ as $h\longrightarrow0^+$~\cite{michielsniculescu2014}, none of which lies on the line.
\end{IEEEproof}

By (G1), small tracking steps avoid branch switching. Completeness can also be certified
without~$Z_k$: the crossings with $h\in(0,H]$ are the zeros $(\omega,h)$ of
$F(\sigma_0+j\omega,h)$ in $[0,\bar\omega(R)]\times[0,H]$, and the Jacobian determinant of
$(\Real F,\Imag F)$ with respect to $(\omega,h)$ equals $|z_c\,\partial_z\Delta|^2\Dc$ by
Theorem~\ref{thm:cd}. Every transversal crossing is thus a regular zero, which interval
Newton methods enclose with a proof that no other zero exists; the sign of this determinant
gives its direction, and the sets $Z_k$ can likewise be certified by subdivision methods
for smooth space curves~\cite{imbach2018}.

\section{Illustrative Example}
\label{sec:example}

Consider the RTDS~\eqref{eq:rtds} with $n=3$, $n_a=1$, and the matrices $A_0$, $A_1$ of~\cite[eq.~(21)]{olgac2002}.
The characteristic equation~\eqref{eq:cheq} has degree~$N = 3$ in
$e^{-hs}$, with
\begin{align*}
a_0(s) &= s^3 + 6 \, s^2 + \tfrac{91}{2} \, s + 111, \\
a_1(s) &= \tfrac{9}{10} \, s^2 - \tfrac{584}{5} \, s - \tfrac{221}{10}, \\
a_2(s) &= \tfrac{909}{10} \, s - \tfrac{1851}{10}, \quad a_3(s) = \tfrac{597}{5}.
\end{align*}

We analyze relative stability of \eqref{eq:cheq} with respect to the lines $\sigma_0=-1/10$ and $\sigma_0=1/2$;  here $\deg D=6$, $a_3$ is constant, and
$E=\{-6.62,-3.04,-1.48,-0.74,-0.35,-0.34\}$ (Lemma~\ref{lem:generic}), so
$\sigma_0=-0.1$ and $\sigma_0=0.5$ satisfy Assumptions~\ref{ass:struct}--\ref{ass:gen}.

\begin{figure}[t]
\centering
\includegraphics[width=0.88\columnwidth]{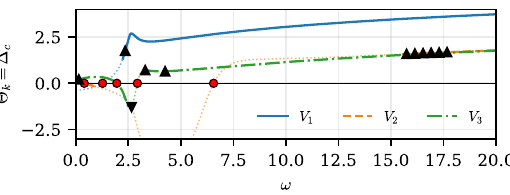}
\caption{The crossing-direction function $\Dc$ along each branch~$V_k$ of
the algebraic set $V = \{\DR = \DI = 0\}$ for $\sigma_0=-0.1$, computed as~$\dot{\Theta}_k$ via
Proposition~\ref{prop:branchid}. Red dots mark $Z$; dotted: $h<0$; triangles: crossings of Table~\ref{tab:crossings}
($\blacktriangle/\blacktriangledown$: $\mathrm{CD}=\pm1$). }
\label{fig:dc}
\end{figure}

\begin{figure}[t]
\centering
\includegraphics[width=0.88\columnwidth]{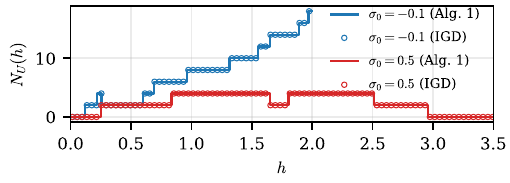}
\caption{Number $N_U(h)$ of characteristic roots in $\Real(s)>\sigma_0$:
Algorithm~\ref{alg:cross} (`Alg.~1', lines) versus spectral discretization of the
infinitesimal generator (`IGD')~\cite{breda2005} with 91 Chebyshev nodes (circles).}
\label{fig:nu}
\end{figure}

\begin{table}[t]
\caption{All crossings on $\Real(s)=-0.1$ with $h\in(0,2]$; $k$: branch;
$\Real\big(\frac{\partial s}{\partial h}\big)=\Real(-\partial_hF/\partial_sF)$ computed independently; $N_U$:
roots in $\Real(s)>\sigma_0$ after~$h_c$.}
\label{tab:crossings}
\centering
\footnotesize
\setlength{\tabcolsep}{4pt}
\begin{tabular}{ccccccc}
\hline
$\omega_c$ & $h_c$ & $k$ & $l$ & $\Dc$ & $\Real\big(\frac{\partial s}{\partial h}\big)$ & $N_U$ \\
\hline
3.305 & 0.120 & 3 & 0 & $+0.709$ & $+4.722$ & 2 \\
15.744 & 0.218 & 2 & $-1$ & $+1.584$ & $+23.44$ & 4 \\
2.657 & 0.256 & 3 & 0 & $-1.286$ & $-2.002$ & 2 \\
16.139 & 0.601 & 2 & $-2$ & $+1.604$ & $+4.046$ & 4 \\
2.353 & 0.692 & 1 & 0 & $+1.755$ & $+0.753$ & 6 \\
16.528 & 0.967 & 2 & $-3$ & $+1.623$ & $+1.653$ & 8 \\
16.913 & 1.316 & 2 & $-4$ & $+1.642$ & $+0.918$ & 10 \\
4.253 & 1.549 & 3 & $-1$ & $+0.648$ & $+0.252$ & 12 \\
17.294 & 1.650 & 2 & $-5$ & $+1.660$ & $+0.596$ & 14 \\
0.145 & 1.892 & 3 & 0 & $+0.203$ & $+0.065$ & 16 \\
17.670 & 1.970 & 2 & $-6$ & $+1.678$ & $+0.425$ & 18 \\
\hline
\end{tabular}
\end{table}

Algorithm~\ref{alg:cross} with $H=2$ gives $R=e^{0.2}$, $\bar\omega(R)=19.31$, and
returns the eleven crossings of Table~\ref{tab:crossings}; an interval Krawczyk search on
$[0,19.32]\times[0,2]$ certifies that these are all crossings with $h\in(0,2]$, with the
signs of Table~\ref{tab:crossings}.

 Independently, $\Real(-\partial_hF/\partial_sF)$, computed directly from~$F$, satisfies~\eqref{eq:ReB}
to four digits, and the resulting $N_U(h)$ coincides with a spectral
discretization~\cite{breda2005} at all grid points (Fig.~\ref{fig:nu}). The roots of $\Delta(s,1)$ are $-2.9$ and $-2\pm2j$, so
$N_U(0^+)=0$: for $h\in(0,2]$, the decay rate exceeds~$0.1$ iff $h<0.1204$, whereas the
system is asymptotically stable for $h\in(0,0.1624)\cup(0.1859,0.222)$~\cite{olgac2002}.

In Fig.~\ref{fig:dc}, $Z$ has five points (red dots).  By Corollary~\ref{cor:invariance} the
crossing direction is invariant on each monotone arc: on $V_3$ the crossings are destabilizing on $[0,1.956)$ and
$(2.934,\infty)$, and stabilizing on $(1.956,2.934)$. 

For $\sigma_0=0.5$, Algorithm~\ref{alg:cross} gives six crossings, all on one branch of~$V$, at
$h\approx0.249,0.835,1.653,1.804,2.511,2.959$ with directions $+,+,-,+,-,-$, and
$\bar h=2.962$ (Proposition~\ref{prop:pos}). As $a_0$ has no root in $\Real(s)>0.5$, the
spectral abscissa is below~$0.5$ exactly for $h\in(0,0.249)\cup(2.959,\infty)$
(Fig.~\ref{fig:nu}). For each phase index $l=-1,-2,-3$, the last crossing
($\omega\approx14.19,11.89,9.15$) is destabilizing (Lemma~\ref{lem:last}(b)).

\section{Conclusion}
\label{sec:conclusion}

We have provided a characterization of boundary-crossing roots
for retarded delay systems on a generic vertical line in the complex
plane. The key technical step---the identification of the crossing-direction
function with the derivative of the phase-delay function along the boundary
algebraic set---reduces the crossing-direction analysis to elementary
real-analytic arguments. As a consequence, we obtain a closed-form
crossing-direction formula that also certifies root simplicity, a generalization of the imaginary-axis
invariance property, a generalization of the Walton--Marshall
destabilizing-last-crossing result, and a bounded delay range for $\sigma_0>0$. Algorithm~\ref{alg:cross}, not meant as an optimized solver, shows how
they reduce the computation of all crossings to a finite enumeration.

\section*{Acknowledgment}
The authors used an AI assistant (Claude, Anthropic) to help draft and edit
the text; all mathematical results, proofs, and
numerical computations were developed by the authors.

\section*{Appendix: Asymptotic Behavior of the Phase--Delay Function}

\begin{lemma}\label{lem:Hdecr}
For any $\sigma_0$ satisfying Assumption~\ref{ass:gen} and every branch $V_k$, there exist a rational
exponent $p_k \geq 1/N$ and a constant $c_k \in \C\setminus\{0\}$ such that,
as $\omega \longrightarrow +\infty$,
\begin{equation}\label{eq:puiseux}
z_k(\omega) = c_k\,\omega^{p_k}\,\big(1 + o(1)\big),
\end{equation}
and this expansion may be differentiated term by term. Consequently, we have:
\begin{equation}\label{eq:lnz}
\begin{aligned}
\ln|z_k(\omega)| & = p_k \, \ln\omega + O(1), \\
\dfrac{d}{d\omega}\ln|z_k(\omega)| & = \dfrac{p_k}{\omega} + o\!\left(\frac{1}{\omega}\right).
\end{aligned}
\end{equation}

\end{lemma}

\begin{IEEEproof}[Proof sketch]
Write $\Delta(\sigma_0+j\omega,z)=\sum_{k=0}^N\tilde a_k(\omega)z^k$ with $\tilde a_k(\omega):=a_k(\sigma_0+j\omega)$.
Since $\deg a_0=n>\deg a_k$ ($k\geq1$), there are $c,C,\omega_1>0$ with
$|\tilde a_0|\geq c|\omega|^n$ and $\sum_{k\geq1}|\tilde a_k|\leq C|\omega|^{n-1}$ for $|\omega|>\omega_1$.
If $|z|\leq1$, then $|\Delta|\geq c|\omega|^n-C|\omega|^{n-1}>0$ for large $|\omega|$; hence, we have
$|z_k|>1$ and $c|\omega|^n\leq|\tilde a_0|=|\sum_{\ell\geq1}\tilde a_{\ell} \, z_k^{\ell}|\leq C|\omega|^{n-1}|z_k|^N$, i.e.,
$|z_k(\omega)|\geq K|\omega|^{1/N}$ with $K:=(c/C)^{1/N}$. Now, as $\omega\longrightarrow+\infty$, the roots admit
convergent Puiseux expansions
$z_k(\omega)=c_k \, \omega^{p_k}\big(1+\sum_{m\geq1}d_{k,m} \, \omega^{-m/q}\big)$, $c_k\neq0$, $p_k\in\mathbb{Q}$,
$q\in\N$~\cite[Ch.~IV]{walker1950}, differentiable term by term; the
lower bound forces $p_k\geq1/N$, and taking $\ln|\cdot|$ gives~\eqref{eq:lnz}.
\end{IEEEproof}

\begin{corollary}\label{cor:asymptotic}
For any $\sigma_0$ satisfying Assumption~\ref{ass:gen}, there exists $\omega_\Theta^* > 0$ such that on
every branch~$V_k$, we have \mbox{$\dot{\Theta}_k(\omega) > 0$} for $|\omega| > \omega_\Theta^*$;
in particular, $\Theta_k$ is strictly increasing on
$(-\infty, -\omega_\Theta^*)$ and on $(\omega_\Theta^*, +\infty)$, with
\mbox{$\Theta_k(\omega) \longrightarrow \pm\infty$} as $\omega \longrightarrow \pm\infty$.
\end{corollary}

\begin{IEEEproof}
By~\eqref{eq:Dhdef} and Remark~\ref{rem:lift}, on~$V_k$ we have
\begin{equation}\label{eq:Thetasplit}
\Theta_k(\omega) = \sigma_0\,\widetilde{\arg}_k(\omega) + \omega \ln|z_k(\omega)|,
\end{equation}
where $\widetilde{\arg}_k$ is the continuous lift of $\atantwo(y_k,x_k)=-\arg z_k$ along~$V_k$ (see Remark~\ref{rem:lift}).

By~\eqref{eq:puiseux}, $\widetilde{\arg}_k$ is bounded and, differentiating term by term,
$\frac{d}{d\omega}\widetilde{\arg}_k=-\Imag\frac{d}{d\omega}\ln z_k=O(\omega^{-1})$. With~\eqref{eq:lnz}, we then get
$\Theta_k(\omega)=p_k\,\omega\ln\omega+O(\omega)\longrightarrow+\infty$ and
\[\dot\Theta_k=\sigma_0\tfrac{d}{d\omega}\widetilde{\arg}_k+\ln|z_k|+\omega\tfrac{d}{d\omega}\ln|z_k|
=p_k\ln\omega+O(1)>0\]
for $\omega$ large. Since the $a_k$'s are real,
$z_k(-\omega)=\overline{z_j(\omega)}$ for the conjugate branch $j$ of~$k$, so
$\Theta_k(-\omega)=-\Theta_j(\omega)+\mathrm{const}$ and $\dot\Theta_k(-\omega)=\dot\Theta_j(\omega)$,
which gives the claims for $\omega\longrightarrow-\infty$.
\end{IEEEproof}

\end{document}